\documentclass{style/nseJournal}
\usepackage{booktabs}
\usepackage[per-mode=symbol]{siunitx}
\usepackage{breqn}
\usepackage{cleveref}
\graphicspath{{figures/}}

\begin{document}

\title{Sensitivity Analysis of Nuclear Heating and Shutdown Dose Rate in OpenMC Neutron-Photon Coupled Transport Simulations} 

\addAuthor{\correspondingAuthor{Bamidele Ebiwonjumi}}{a}
\correspondingEmail{bamidele@mit.edu}
\addAuthor{Ethan E. Peterson}{a,b}

\addAffiliation{a}{Massachusetts Institute of Technology, Plasma Science and Fusion Center\\ 77 Massachusetts Ave, Cambridge, Massachusetts 02139}
\addAffiliation{b}{Massachusetts Institute of Technology, Nuclear Science and Engineering Department\\ 77 Massachusetts Ave, Cambridge, Massachusetts 02139}

\addKeyword{Fixed-Source}
\addKeyword{OpenMC}
\addKeyword{Sensitivity Analysis}
\addKeyword{Nuclear Heating}
\addKeyword{Shutdown Dose Rates}

\titlePage

\begin{abstract}
Sensitivity analysis capabilities are important applications in fusion reactor designs and engineering workflows where they can help understand the impact of modeling parameter uncertainties in nuclear data and material compositions on critical responses like the tritium breeding ratio (TBR), shutdown dose rates (SDR), nuclear heating, and radiation damage. Uncertainties exists in nuclear data for fusion applications, and the goal of this work is to implemented adjoint- and perturbation theory-based fixed-source and generalized response sensitivity methods within the OpenMC Monte Carlo code for neutron-photon coupled transport simulations. This paper derives the coupled sensitivity analysis methodology. The adjoint-based sensitivity coefficients are verified with direct perturbation estimates for a nuclear heating calculation in the Fusion Neutron Source (FNS) Clean Benchmark Experiment on iron assembly and a SDR calculation in the Frascati Neutron Generator (FNG) ITER dose rate benchmark. The OpenMC sensitivities are found to be in good agreement with reference results.
\end{abstract}

\section{Introduction}
Multi-species radiation transport is a necessary extension of single particle Monte Carlo simulations for fusion systems, where predictions of nuclear heating and activation depend on the evolution and distribution of secondary particle radiation fields generated by high-energy D-T neutrons. However, few methods are available for investigating the effect of input perturbation in Monte Carlo coupled transport simulation and for propagating nuclear data uncertainties to secondary responses of interest. The literature on the subject of sensitivity analysis in coupled transport simulation is limited~\cite{williams2007sensitivity}~\cite{kodeli2025kfk}. The works of ~\cite{perfetti2024sensitivity}~\cite{olguin2025gear} addresses the sensitivity analyses of electron-photon coupled transport problems due to nuclear data of the radiation particles. Sensitivity analyses of coupled single particle radiation field to material evolution is investigated in ~\cite{williams1979development}~\cite{murphy2025development} to unravel how the nuclide inventory evolution is impacted by neutron nuclear data and decay data of radionuclides produced from neutron irradiation. For fusion reactor design and analysis applications, D-T neutrons are coupled to photons emitted by radionuclides produced from neutron irradiation and this needs to be considered in sensitivity analyses. The photons during their transport and interactions, subsequently produce electrons and positrons which in turn create photons through thick target bremsstrahlung approximation, atomic relaxation and annihilation, leading to a cascade of secondary particles which must be considered in sensitivity analysis. The presence of uncertainties in nuclear data and modeling parameters employed in fusion reactors highlight the need for capabilities to propagate these uncertainties to responses of interest and design safety parameters in order to satisfy regulatory and licensing requirements. These uncertainties also have economics and cost implications. Few percent uncertainties in tritium breeding ratio (TBR) means thick tritium breeding blanket and more lithium enrichment. Uncertainty on the nuclear heating implies a margin that requires additional cryoplant capacity to cover. Large uncertainty in shutdown dose rates (SDR) translates into longer maintenance schedule and personnel access. Previous work implemented adjoint and generalized perturbation theory (GPT) based and generalized response sensitivity methods within OpenMC for fixed-source Monte Carlo neutron transport problems~\cite{ebiwonjumi2026preliminary}. This work seeks to implement the sensitivity methods in fixed-source Monte Carlo photon transport and neutron-photon coupled simulations. The present work would enable the computation of the sensitivities of photon heating (which includes electron and positron heating) and SDR in fusion reactors. The aim of this work is to determine the sensitivities of the aforementioned nuclear responses to nuclear data and material compositions in fusion energy systems. Response sensitivities are needed to prioritize gaps in nuclear data that impact the economics and safety of fusion reactor designs. Although, there are currently no covariance data for photo-atomic cross-sections, the sensitivities are important in propagating uncertainties in these cross-sections to quantities of interest when covariance become available. In addition, photon responses in fusion reactors are induced by neutron interaction indirectly, hence, photon responses are sensitive to neutron cross-sections. It is these sensitivities that this work is performed to estimate. These sensitivities can then be used to propagate the neutron cross-section uncertainties to the photon responses of interest.

Contributon Theory applied to electro-photon coupled simulation in~\cite{perfetti2024sensitivity}~\cite{olguin2025gear} is adapted to neutron-photon coupled problems in this work to calculate the sensitivities of neutron-induced photon heating and SDR. The method is implemented in the OpenMC Monte Carlo code and applied to two problems: the Fusion Neutron Source (FNS) Clean Benchmark Experiment on iron assembly and Frascati Neutron Generator (FNG) dose rate benchmark. The sensitivities calculated by OpenMC are compared to direct perturbation estimates. The comparison does not only show comparable accuracy, it shows that the agreement is good, demonstrating that the method is validated.

\section{Theory}
\label{sec:theory}
The relative sensitivity coefficient is defined as the ratio of the fractional change in the response $R$ to the fractional change in input parameter $\alpha$,

\begin{equation}\label{eq:rel_sens}
S = \frac{\partial R / R}{\partial \alpha / \alpha}
\end{equation}

In this work, the responses include particle flux, absolute reaction rates and responses which are linear functionals of the flux. The input parameter represents nuclear data. The response in the coupled transport simulation, which can be a combination of responses produced by neutron and photon fluxes, can be written as:

\begin{equation}\label{eq:response}
R = \langle f_n, \psi \rangle + \langle f_p, \phi \rangle
\end{equation}

where $f_n$ and $f_p$ are the neutron and photon response functions respectively e.g., reaction cross-sections, $\psi$ and $\phi$ are the forward neutron and photon angular fluxes, and the angle brackets denote integration over all phase space (position, direction, and energy). The sensitivity coefficient can be expressed by substituting Eq.~\eqref{eq:response} into Eq.~\eqref{eq:rel_sens}:

\begin{equation}\label{eq:deriative}
S_R,_\alpha = \frac{\alpha}{R} \left[ \left\langle \frac{\partial f_n}{\partial \alpha}, \psi \right\rangle + \left\langle \frac{\partial f_p}{\partial \alpha}, \phi \right\rangle
+ \left\langle f_n, \frac{\partial \psi}{\partial \alpha } \right\rangle + \left\langle f_p, \frac{\partial \phi}{\partial \alpha } \right\rangle \right ].
\end{equation}

The first and second terms are referred to as the direct effect, which when multiplied by $\alpha$, is the reaction rate if $f_R$ is a function of $\alpha$ and zero otherwise. The third and fourth terms are referred to as the indirect effect and requires the use of perturbation theory and the forward and adjoint transport equations because it captures how $\alpha$ impacts the flux and its influence on $R$.

The forward and adjoint transport equations that govern the balance of neutron flux in a system subject to an external neutron source $Q$ can be given as:

\begin{equation}\label{eq:forward_neutron_transport}
H\psi = Q + P\phi = Q_t
\end{equation}
\begin{equation}\label{eq:adjoint_neutron_transport}
H^\dagger \psi^\dagger = S^\dagger + p^\dagger\phi^\dagger
\end{equation}

$H$ is the forward neutron transport operator, $H^\dagger$ its adjoint, $Q$ is the external neutron source, and $S^\dagger$ is the adjoint neutron source. In the forward neutron transport equation, neutrons create photons via the $p\psi$ operator. For the sake of this derivation we assume photons create neutrons via the $P\phi$ operator. For systems with photon flux and external photon source $q$, the forward and adjoint transport equations can be written as:

\begin{equation}\label{eq:forward_photon_transport}
h\phi = q + p\psi = q_t
\end{equation}
\begin{equation}\label{eq:adjoint_photon_transport}
h^\dagger \phi^\dagger = s^\dagger + P^\dagger\psi^\dagger
\end{equation}

The adjoint sources $S^\dagger$ and $s^\dagger$ are defined in a way to enable the computation of the indirect term:

\begin{equation}\label{eq:adjoint_neutron_source}
S^\dagger=\frac{1}{R} \frac{\partial R} {\partial \psi} = f_n
\end{equation}
\begin{equation}\label{eq:adjoint_photon_source}
s^\dagger=\frac{1}{R} \frac{\partial R} {\partial \phi} = f_p
\end{equation}

Multiplying the derivative of Eq.~\eqref{eq:forward_neutron_transport} by the adjoint function and integrating over all phase space results in:

\begin{equation}\label{eq:deriv1}
\left\langle \psi^\dagger, H \frac{\partial \psi}{\partial \alpha} \right\rangle = \left\langle \psi^\dagger, \frac{\partial Q}{\partial \alpha} \right\rangle +  \left\langle \psi^\dagger, P \frac{\partial \phi}{\partial \alpha} \right\rangle 
+ \left\langle \psi^\dagger, \frac{\partial P}{\partial \alpha} \phi \right\rangle - \left\langle \psi^\dagger, \frac{\partial H}{\partial \alpha} \psi \right\rangle 
\end{equation}

Applying the property of adjoint to the left-hand side of Eq.~\eqref{eq:deriv1} and substituting Eq.~\eqref{eq:adjoint_neutron_transport}, we have an expression for the third term in Eq.~\eqref{eq:deriative}:

\begin{equation}\label{eq:lhs_eq3}
\left\langle \psi^\dagger, H \frac{\partial \psi}{\partial \alpha} \right\rangle 
= \left\langle \frac{\partial \psi}{\partial \alpha}, H^\dagger\psi^\dagger \right\rangle = \left\langle f_n, \frac{\partial \psi}{\partial \alpha} \right\rangle + \left\langle p^\dagger\phi^\dagger, \frac{\partial \psi}{\partial \alpha} \right\rangle
\end{equation}

Multiplying the derivative of Eq.~\eqref{eq:forward_photon_transport} by the adjoint function and integrating over all phase space gives:

\begin{equation}\label{eq:deriv1a}
\left\langle \phi^\dagger, h \frac{\partial \phi}{\partial \alpha} \right\rangle = \left\langle \phi^\dagger, \frac{\partial q}{\partial \alpha} \right\rangle + \left\langle \phi^\dagger, p \frac{\partial \psi}{\partial \alpha} \right\rangle 
+ \left\langle \phi^\dagger, \frac{\partial p}{\partial \alpha} \psi \right\rangle - \left\langle \phi^\dagger, \frac{\partial h}{\partial \alpha} \phi \right\rangle 
\end{equation}

Applying the property of adjoint to the left-hand side of Eq.~\eqref{eq:deriv1a} and substituting Eq.~\eqref{eq:adjoint_photon_transport}, results in an expression for the fourth term in Eq.~\eqref{eq:deriative}:

\begin{equation}\label{eq:rhs_eq3}
\left\langle \phi^\dagger, h \frac{\partial \phi}{\partial \alpha} \right\rangle 
= \left\langle \frac{\partial \phi}{\partial \alpha}, h^\dagger\psi^\dagger \right\rangle = \left\langle f_p, \frac{\partial \phi}{\partial \alpha} \right\rangle + \left\langle P^\dagger\psi^\dagger, \frac{\partial \phi}{\partial \alpha} \right\rangle
\end{equation}

The adjoint property is also applied to the second terms on the right-hand side of Eqs.~\eqref{eq:deriv1} and~\eqref{eq:deriv1a}. These terms become identical to the second terms on the right-hand side of Eqs.~\eqref{eq:rhs_eq3} and~\eqref{eq:lhs_eq3}, respectively. These cancel out on substituting Eqs.~\eqref{eq:lhs_eq3} and ~\eqref{eq:rhs_eq3} into Eq.~\eqref{eq:deriative}. We thus have:

\begin{dmath}
\label{eq:eq14}
S_R,_\alpha = \frac{\alpha}{R} \left[ \left\langle \frac{\partial f_n}{\partial \alpha}, \psi \right\rangle + \left\langle \frac{\partial f_p}{\partial \alpha}, \phi \right\rangle + \left\langle \psi^\dagger, \frac{\partial Q}{\partial \alpha} \right\rangle 
- \left\langle \psi^\dagger, \frac{\partial H}{\partial \alpha} \psi \right\rangle
+ \left\langle \psi^\dagger, \frac{\partial P}{\partial \alpha} \phi \right\rangle + \left\langle \phi^\dagger, \frac{\partial q}{\partial \alpha} \right\rangle - \left\langle \phi^\dagger, \frac{\partial h}{\partial \alpha} \phi \right\rangle + \left\langle \phi^\dagger, \frac{\partial p}{\partial \alpha} \psi \right\rangle \right ]
\end{dmath}

This can be written as:

\begin{equation}\label{eq:rel_sens2}
S_R,_\alpha = \frac{\langle f_n,_\alpha, \psi \rangle + \langle f_p,_\alpha, \phi \rangle + \langle \psi^\dagger, Q_\alpha \rangle - \langle \psi^\dagger, H_\alpha \psi \rangle + \langle \psi^\dagger, P_\alpha \phi\rangle + \langle \phi^\dagger, q_\alpha \rangle-\langle \phi^\dagger, h_\alpha \phi \rangle + \langle \phi^\dagger, p_\alpha \psi\rangle}{R} 
\end{equation}

where:
\begin{itemize}
\item $f_n,_\alpha$/$f_p,_\alpha$: portion of the neutron/photon response function that depends on nuclear data $\alpha$,
\item $\psi^\dagger$/$\phi^\dagger$: adjoint neutron/photon angular flux,
\item $Q_\alpha$/$q_\alpha$: portion of the external neutron/photon source impacted by the nuclear data $\alpha$,
\item $H_\alpha$/$h_\alpha$: portion of the neutron/photon collision, scattering, and fission transport operators depending on nuclear data $\alpha$,
\item $P_\alpha\phi$/$p_\alpha\psi$: portion of the secondary source impacted by nuclear data $\alpha$.
\end{itemize}

\section{Methodology}
\label{sec:methodology}

The adjoint flux can be computed from the Contributon Theory~\cite{williams1977relations} which has been adapted to continuous-energy Monte Carlo eigenvalue simulation in the CLUTCH method~\cite{perfetti2016scale}. To compute the adjoint flux in an eigenvalue sensitivity analysis, Contributon theory equates all the neutron sources to the fission source weighted by the system eigenvalue,

\begin{equation}\label{eq:eig_transport_eq}
Q = \lambda F \psi
\end{equation}

Taking the inner product of Eq.~\eqref{eq:eig_transport_eq} with the adjoint flux:

\begin{equation}\label{eq:deriv2}
\langle \psi^\dagger, Q \rangle=\langle \psi^\dagger, \lambda F \psi \rangle.
\end{equation}

Considering a single neutron traveling in phase-space $\tau$ such that:

\begin{equation}\label{eq:deriv3}
Q = Q_o\delta(\tau)
\end{equation}

Eqs.~\eqref{eq:deriv2} and ~\eqref{eq:deriv3} can be expressed as the Green's function:

\begin{equation}
\psi^\dagger(\tau)=\frac{\lambda}{Q_o} \psi^\dagger(r)F(r)\psi(\tau \to r), 
\end{equation}

which states that the importance of the particle traveling in phase-space $\tau$ is determined by the number of fission neutrons it creates at location \textit{r} after leaving $\tau$, weighted by the importance of the daughter fission neutrons.

To adapt the existing Contributon Theory to fixed-source coupled radiation transport, a similar process is done for the neutron balance equations in Eqs.~\eqref{eq:forward_neutron_transport} and ~\eqref{eq:adjoint_neutron_transport}. Taking the inner product of the forward equation weighted by the adjoint flux and the inner product of the adjoint equation weighted by the forward flux, 

\begin{equation}\label{eq:deriv4}
\langle \psi^\dagger, H \psi \rangle=\langle \psi^\dagger, Q_t \rangle
\end{equation}
\begin{equation}\label{eq:deriv5}
\langle \psi, H^\dagger \psi^\dagger \rangle=\langle \psi, S^\dagger  + p^\dagger\phi^\dagger\rangle.
\end{equation}

Applying the property of the adjoint (the left-hand side of Eqs. ~\eqref{eq:deriv4} and ~\eqref{eq:deriv5} are identical) gives:

\begin{equation}\label{eq:deriv5b}
\langle \psi^\dagger, Q_t \rangle=\langle \psi, S^\dagger +p^\dagger\phi^\dagger\rangle.
\end{equation}

Again, considering a neutron or photon source of one single particle traveling in phase-space. From Eq.~\eqref{eq:deriv5b}, we can compute the adjoint neutron flux from the Green's function: 

\begin{equation}\label{eq:deriv6}
\psi^\dagger(\tau)=\psi(\tau \to r)S^\dagger + \phi^\dagger p\psi(\tau \to r). 
\end{equation}

$\psi(\tau \to r)$ is a transfer function which is equal to the number of particles produced at all energies and directions at \textit{r} due to a source particle born at $\tau$. The adjoint flux calculation from the CLUTCH method then estimates the importance of a particle $\psi^\dagger(\tau)$ as how much the particle and its secondaries (represented by the second term on the right-hand side of Eq.~\eqref{eq:deriv6}) contribute to some response of interest. The adjoint flux of a particle (or its secondary) is the flux generated by the particle or its secondaries in the response region \textit{r} weighted by the adjoint source. Eq.~\eqref{eq:deriv6} is evaluated in an OpenMC forward simulation as the weighted flux of the particle scoring in the detector region. The adjoint flux is then applied in Eq.~\eqref{eq:rel_sens2} within the same OpenMC simulation to tally the sensitivity coefficients.

\subsection{Implementation: Sensitivity of Photon Response to Neutron Data}
OpenMC's modification incorporates sensitivity analysis in fixed-source coupled transport mode for responses such as photon heating and dose. The adjoint flux is calculated during the same run as the sensitivity coefficients. During the transport of a particle, the $H_\alpha\psi$ term is calculated for each nuclear data whose perturbation is required. How the $H_\alpha\psi$ term is calculated can be found in~\cite{alhajri2020monte,ebiwonjumi2026preliminary}. This is then multiplied by the importance of that particle. This product is accumulated for every particle in each batch and each response of interest in the sensitivity analysis. The first two terms in Eq.~\eqref{eq:rel_sens2} are the response reaction rate from $\alpha$. The third and sixth terms are the adjoint-weighted source from $\alpha$. The fourth and seventh terms are the adjoint-weighted interaction rate, scattering, and fission sources from $\alpha$. The first two terms (or direct terms) are only calculated if, for example, $f_n$ is the total tritium production rate and $\alpha$ is $^{6}$Li microscopic tritium production cross-section. The third and sixth terms terms (i.e., the adjoint-weighted sources) accounts for physical events of various nuclides that could impact the fixed external source and there is no such dependence in this work. For the problems considered in this work, the adjoint-weighted transport (fourth and seventh terms in Eq.~\eqref{eq:rel_sens2}) encompasses the scattering and total interaction rates computed in OpenMC based on the modification of routines implemented for eigenvalue~\cite{alhajri2020monte} and fixed-source sensitivity ~\cite{ebiwonjumi2026preliminary}. 

For coupled problems, the importance of a secondary particle can be attributed to the parent particle that created it. In other words, for sensitivity of photon response to neutron data, the adjoint neutron flux is the importance of all photons created by a single neutron. Currently, within the development version of OpenMC, photo-nuclear reactions aren't treated. Thus, from Eq.~\eqref{eq:rel_sens2}, the sensitivity of a photon response to neutron data reduces to:

\begin{equation}\label{eq:rel_sens_spnd}
S_R,_\alpha = \frac{- \langle \psi^\dagger, H_\alpha \psi \rangle  + \langle \phi^\dagger, p_\alpha \psi\rangle}{R} .
\end{equation}

In Eq.~\eqref{eq:rel_sens_spnd}, the transport and collision operator term $H_\alpha\psi$ is accumulated during the neutron transport and secondary photons inherit this term at birth ($p_\alpha\psi$), so that we can estimate the first term in the numerator of Eq.~\eqref{eq:rel_sens_spnd}. OpenMC creates photons implicitly in a neutron-photon coupled problem, i.e., the photons aren't actually created from the collision that occurs but before it. The reaction that created the photon is not necessarily the neutron interaction that actually occurs. For sensitivity calculation, the neutron interaction that actually occurs is captured in the collision operator part of the $H_\alpha\psi$ term while the reaction that created the photon is captured in the photon production operator term $p_\alpha\psi$. At least one photon is usually created implicitly. If a secondary photon scores in the detector, it means the parent neutron is important. The two terms in the numerator of Eq.~\eqref{eq:rel_sens_spnd} represent the indirect and direct effects respectively and these can be calculated during the forward run. Secondary photons, electrons and positrons created during photon transport also inherit the transport and collision operator of their parent. The transport and collision operator inheritance avoids (i) storing the parent particle's forward transport/collision information and (ii) moving backwards through the parent particle's history if the secondary particle scored at the detector. The implementation of the sensitivity of photon response to photo atomic data is not discussed in this work since it follows the similar implementation for single particle transport already presented in~\cite{ebiwonjumi2026preliminary}.

\section{Results}
\label{sec:results}

This section presents the interpretation of results from two problems
that allows us to assess the accuracy and application of the fixed-source coupled transport sensitivity implementation in OpenMC. The calculation results are obtained from a modified version of OpenMC version 0.15.4 branched from~\cite{ebiwonjumi_openmc_sensitivity}. First, we apply the sensitivity analysis to the Fusion Neutron Source (FNS) Clean Benchmark Experiment on iron assembly involving measurements of gamma flux and heating~\cite{Maekawa01021997}. Next, the sensitivity analysis is performed on the FNG ITER dose benchmark which measures the SDR in a central air cavity inside steel blocks with layers of perspex~\cite{batistoni2002benchmark}. The two benchmarks can be found in the Shielding INtegral Benchmark Archive and Database (SINBAD)~\cite{kodeli2021sinbad}. The OpenMC results from the application problems are compared against direct perturbation estimates to establish the correctness of the method developed for important fusion energy applications. 

\subsection{FNS Clean Benchmark Experiment on Iron Assembly}
\label{sec:test_problem_1}

\begin{figure}[!ht]
    \centering
    \includegraphics[scale=0.9]{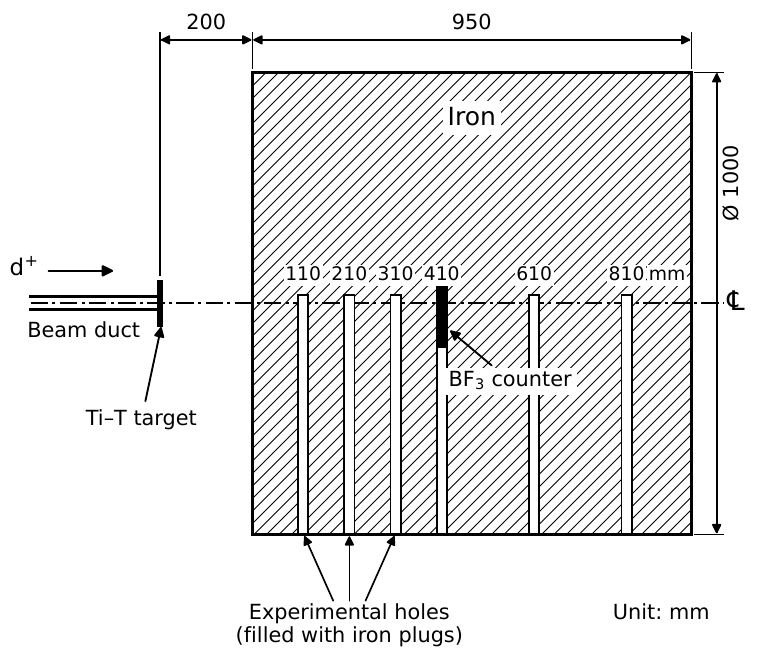}
    \caption{Iron cylindrical experimental assembly~\cite{Maekawa01021997}.}
    \label{fig:fnsfe}
\end{figure}

The FNS clean benchmark experiment on iron~\cite{Maekawa01021997} from the Shielding Integral Benchmark Archive and Database (SINBAD)~\cite{kodeli2021sinbad} is used to verify the fixed-source coupled transport sensitivity analysis. The iron experimental assembly has a cylindrical shape (shown in \Cref{fig:fnsfe}) 95 cm long and 100 cm in diameter, with impurities: 0.834 wt.\% manganese, 0.185 wt.\% carbon, and 0.148 wt.\% silicon. The gamma heating is measured at ten locations within the assembly using Thermoluminescent dosimeters (TLDs). The neutron heating is not measured in the experiment. Only the experimental assembly is modeled and this is done in the R-Z geometry. An isotropic, 14 MeV, point neutron source is used to represent the D-T source. Information about the experimental assembly, specifications, and material compositions can be found in~\cite{maekawa1998data}. The neutron heating can be calculated using the heat production cross-sections (Kinetic Energy Release in Materials (KERMA)) which also serve as the detector response function and adjoint source for the adjoint flux calculation. Because the neutron heating is not measured in the experiment, only the sensitivity coefficients of photon heating and other photon responses with respect to neutron reaction and photo atomic interaction cross-sections are presented in detail. The term gamma heating will be used in this paper to refer to photon heating with contributions from the electrons and positrons. All the simulations use ENDF/B-VII.1 data.  

\subsubsection{Sensitivity of Photon Responses to Neutron and Photon Cross-section}
The energy-integrated photon heating sensitivity coefficients in the center of the cylinder is compared to direct perturbation estimates in \Cref{tab:sens_coeff_cell_17} and \Cref{tab:sens_coeff_cell_17_led}. The OpenMC sensitivities shown in the tables are a summation of results calculated for all the partial reaction channels. The tables include comparison of other nuclear responses and breaks down the contributions of the four particles (neutrons, photons, electrons, and positrons) to the nuclear heating. The gamma heating sums heating contributions from photons, electrons, and positrons while the nuclear heating sums contributions from all four particles. This table also show that about 83\% of the nuclear heating come from the gammas (photons, electrons and positrons), 91\% of the gamma heating is due to the electrons and the neutrons only contribute 17\% of the nuclear heating. The gamma and nuclear heating sensitivity coefficients can be obtained by weighting each particle's heating relative sensitivity by that particle's fractional contribution to the gamma/nuclear heating or by summing the un-normalized heating sensitivities from each particle before normalizing to the total heating. 

For the direct perturbation, a $\pm1\%$ perturbation was used on all the {$^{56}$Fe} neutron reaction cross-sections. Except for the neutron heating, the density perturbation is not used primarily because it perturbs both the neutron and photon total cross-sections simultaneously in a coupled simulation. Consequently, the direct perturbation sensitivity coefficient for photon responses would include the sensitivity of the response to neutron and photon data. Although these sensitivities can be computed individually with the methodology presented in \Cref{sec:methodology} and summed for the photon responses, it was determined to examine these two sensitivities individually since it is possible to separate the effects due to neutron and photon cross-sections in separate runs. Thus the sensitivity data will present results with respect to neutron and photon cross-sections separately. The direct perturbation results reported in \Cref{tab:sens_coeff_cell_17} involved three simulations per response, each with different random number seeds to produce a central finite difference estimate. The center of the cylinder experiences increased flux depression and decreased response due to increased perturbation, hence the negative sensitivities, except for those of the positron heating. The positive positron sensitivity is likely due to the hard photon spectrum required for their creation above 1.022 MeV. Increased elastic scattering in the iron moderates more neutrons around the center of the iron assembly, thus more neutrons are absorbed there. Increased {$^{56}$Fe}{$(n,\gamma)$} will increase the production of 7 - 8 MeV capture gammas and increase the annihilation pairs. The positron sensitivities are small in size and have statistical error much larger than 10\% which will require larger particle histories or larger perturbation size to resolve. Moreover, the statistical error of the positron sensitivities are not shown. The OpenMC neutron heating and photon flux sensitivity to {$^{56}$Fe} total neutron cross-section is in good agreement (0.5\% and 0.4\%, respectively) with direct perturbation, the difference being within one standard deviation. For photon and electron heating, the agreement is also good and within 3\% at one standard deviation. The gamma and nuclear heating also agree well within 1.1\% and 0.6\%, respectively, at one standard deviation.

\begin{table}[!ht]
    \centering
    \caption{Energy-integrated sensitivity in [\%/\%] of nuclear responses in the center of the iron assembly to {$^{56}$Fe} total neutron cross-section. The heating and flux are in units of eV/source and {\#-cm} respectively. The gamma heating is the contribution from photons, electrons and positrons. The nuclear heating is the sum of the neutron and gamma heating. Percent relative statistical errors at 1$\sigma$ are given in parentheses.*Statistical error is more than 10\%.}
    \begin{tabular}{lccc}
        \toprule
         \text{Response} & \text{} & \text{Direct perturbation} & \text{OpenMC} \\ \midrule
         \text{Photon flux}          & \num{9.7132 e-3} (0.08) & \num{-1.2437} (0.95) & \num{-1.2482} (0.58) \\ 
         \text{Neutron heating}      & \num{4.6956 e+2 } (0.08) & \num{-1.6938} (1.06) & \num{-1.7030} (0.61) \\ 
         \text{Photon heating}     & \num{3.0229 e-1} (0.06) & \num{-1.1608} (4.72) & \num{-1.1348} (1.97) \\ 
         \text{Electron heating}    & \num{2.1352 e+3} (0.02) & \num{-0.8768} (2.62)  & \num{-0.8518} (2.21) \\ 
         \text{Positron heating}   & \num{2.1469 e+2} (0.09) & \num{0.2652}*  & \num{0.1085}* \\ 
         \text{Gamma heating}     & \num{2.3502 e+3} (0.02) & \num{-0.7722} (2.90)  & \num{-0.7641} (2.45) \\ 
         \text{Nuclear heating}  & \num{2.8198 e+3} (0.11) & \num {-0.9247} (2.04)  &  \num{-0.9195} (1.71) \\ \bottomrule
    \end{tabular}
    \label{tab:sens_coeff_cell_17}
\end{table}

The sensitivity coefficients due to the photon cross-section perturbation (a $\pm5\%$ perturbation was used on all the iron photo atomic interaction cross-sections) are shown in \Cref{tab:sens_coeff_cell_17_led}. Since the photon data are stored per element and all the iron isotopes have their photon data perturbed, to ensure consistent comparison, the direct perturbation results in \Cref{tab:sens_coeff_cell_17_led} correspond to the {$^{56}$Fe} share based on isotopic ratio, since this is what the OpenMC sensitivity due to photon data calculates. Sensitivities to the other iron isotopes {$^{54,57,58}$Fe} are required to obtain the total sensitivity to the iron element. The neutron heating is not affected by the photon cross-section but retained in this table since its response contributes to the nuclear heating total. The OpenMC photon flux sensitivity to {$^{56}$Fe} share of iron total photon cross-section is in good agreement (0.3\%) with direct perturbation, the difference being within one standard deviation. For photon and electron heating sensitivities, the agreement with direct perturbation is 7.4\% (within two standard deviations) and 2.6\% (within one standard deviation), respectively. Although the positron heating sensitivities has large statistical error around 10\% due to their small size, being one order of magnitude smaller than the other sensitivities, the relative difference between OpenMC and direct perturbation is 8.5\% and within one standard deviation. Both the gamma and nuclear heating sensitivities also agree well between OpenMC and direct perturbation, within 2\% at one standard deviation. 

Comparing \Cref{tab:sens_coeff_cell_17} and \Cref{tab:sens_coeff_cell_17_led}, it can be seen that the sensitivity to neutron data dominates, because most of the neutrons having being born at the source and away from the center of the assembly, will travel more distance to reach the center of the assembly, compared to the photons which are born inside the cylinder and especially those born around the center of the assembly, these will travel relatively less distance to reach the assembly center where the responses are calculated. Furthermore, the sum of the OpenMC results in \Cref{tab:sens_coeff_cell_17} and \Cref{tab:sens_coeff_cell_17_led} are compared to the {$^{56}$Fe} density direct ($\pm1\%$) perturbation reference in \Cref{tab:sens_coeff_cell_17_dens}. Except for the positron heating which is affected by large statistical errors of more than 10\%, the agreement for the responses is good: neutron heating (0.5\%), photon flux (1\%), photon heating (3.9\%), electron heating (1.4\%), gamma heating (0.1\%), and nuclear heating (0.04\%). The photon and positron heating agree within 1.3$\sigma$ and the other responses all agree within 1$\sigma$.

\begin{table}[!ht]
    \centering
    \caption{Energy-integrated sensitivity in [\%/\%] of nuclear responses in the center of the iron assembly to {$^{56}$Fe} share of iron total photon cross-section. The heating and flux are in units of eV/source and {\#-cm} respectively. The gamma heating is the contribution from photons, electrons and positrons. The nuclear heating is the sum of the neutron and gamma heating. Percent relative statistical errors at 1$\sigma$ are given in parentheses. *Statistical error is more than 10\%.}
    \begin{tabular}{lccc}
        \toprule
         \text{Response} & \text{} & \text{Direct perturbation} & \text{OpenMC} \\ \midrule
         \text{Photon flux}          & \num{9.7132 e-3} (0.08) & \num{-1.0950} (1.00) & \num{-1.0915} (0.47) \\ 
         \text{Neutron heating}      & \num{4.6956 e+2 } (0.08) & \text{-} & \text{-} \\
         \text{Photon heating}     & \num{2.3356 e-1} (0.07) & \num{-0.1716} (4.42) & \num{-0.1589} (3.74) \\ 
         \text{Electron heating}    & \num{2.1213 e+3} (0.03) & \num{-0.1697} (2.06)  & \num{-0.1653} (1.77) \\ 
         \text{Positron heating}   & \num{2.2443 e+2} (0.09) & \num{-0.0900}*  & \num{-0.0976}* \\ 
         \text{Gamma heating}     & \num{2.3460 e+3} (0.02) & \num{-0.1624} (2.09)  & \num{-0.1591} (1.76) \\ 
         \text{Nuclear heating}  & \num{ 2.8156 e+3} (0.11) & \num{-0.1355} (2.07)  &  \num{-0.1328} (1.73) \\ \bottomrule
    \end{tabular}
    \label{tab:sens_coeff_cell_17_led}
\end{table}

\begin{table}[!ht]
    \centering
    \caption{Energy-integrated sensitivity in [\%/\%] of nuclear responses in the center of the iron assembly to {$^{56}$Fe} density. The heating and flux are in units of eV/source and {\#-cm} respectively. The gamma heating is the contribution from photons, electrons and positrons. The nuclear heating is the sum of the neutron and gamma heating. Percent relative statistical errors at 1$\sigma$ are given in parentheses. *Statistical error is more than 10\%.}
    \begin{tabular}{lccc}
        \toprule
         \text{Response} & \text{} & \text{Direct perturbation} & \text{OpenMC} \\ \midrule
         \text{Photon flux}          & \num{9.7132 e-3} (0.08) & \num{-2.3176} (2.04) & \num{-2.3397} (0.38) \\ 
         \text{Neutron heating}      & \num{4.6956 e+2 } (0.08) & \num{-1.6938} (1.06) & \num{-1.7030} (0.61) \\
         \text{Photon heating}     & \num{2.3356 e-1} (0.07) & \num{-1.2450} (3.20) & \num{-1.2937} (1.80) \\ 
         \text{Electron heating}    & \num{2.1213 e+3} (0.03) & \num{-1.0320} (1.64)  & \num{-1.0171} (1.87) \\ 
         \text{Positron heating}   & \num{2.2443 e+2} (0.09) & \num{0.1451}*  & \num{0.0109}* \\ 
         \text{Gamma heating}     & \num{2.3460 e+3} (0.02) & \num{-0.9245} (1.76)  & \num{-0.9232} (2.05) \\ 
         \text{Nuclear heating}  & \num{ 2.8156 e+3} (0.11) & \num{-1.0518} (1.33)  &  \num{-1.0522} (1.51) \\ \bottomrule
    \end{tabular}
    \label{tab:sens_coeff_cell_17_dens}
\end{table}

\begin{figure}[!ht]
    \centering
    \includegraphics[scale=0.9]{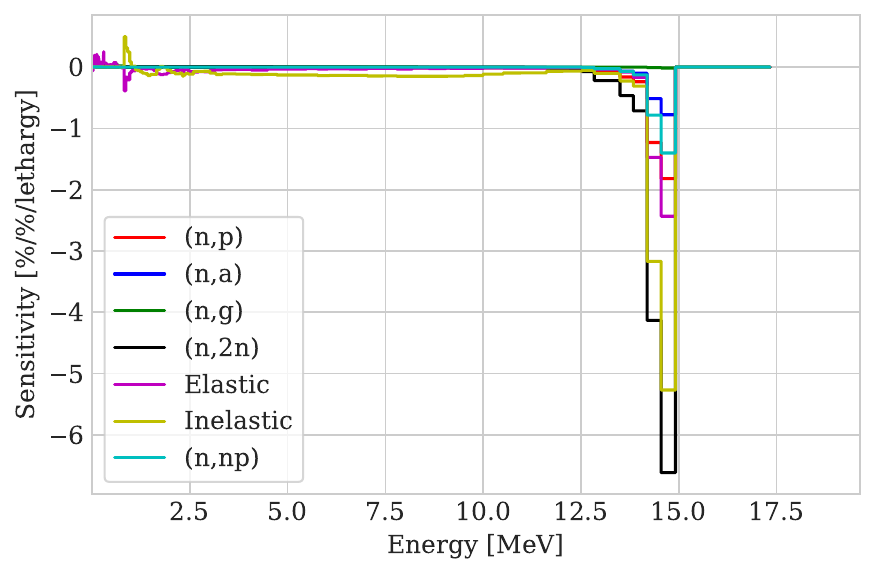}
    \caption{Sensitivity of photon flux in the center of the iron assembly to {$^{56}$Fe} neutron cross-sections.}
    \label{fig:pflux_sens_ndat}
\end{figure}

\begin{figure}[!ht]
    \centering
    \includegraphics[scale=0.9]{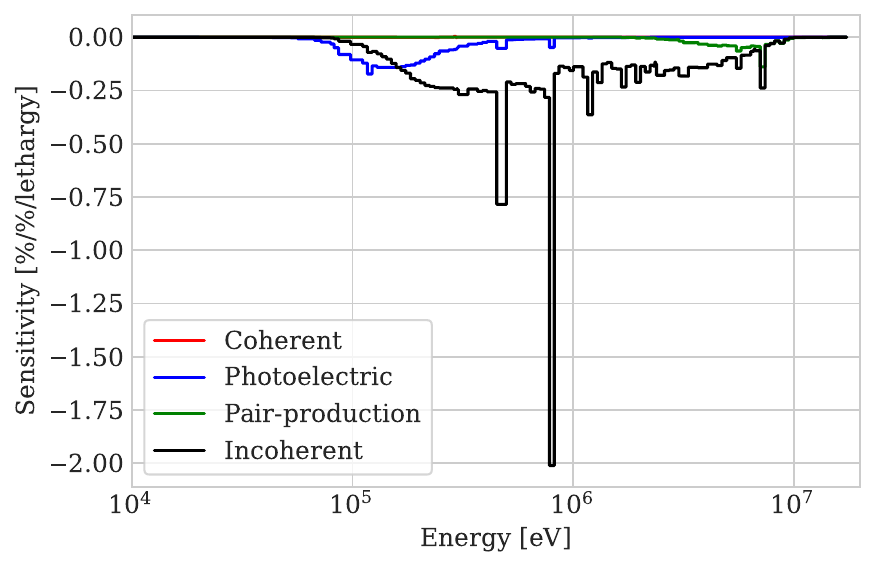}
    \caption{Sensitivity of photon flux in the center of the iron assembly to {$^{56}$Fe} share of the photon cross-sections.}
    \label{fig:pflux_sens_pdat}
\end{figure}

In the iron cylinder coupled problem, the prompt spectrum will be dominated by photons around 1 MeV, especially the 847 keV line from inelastic scattering on {$^{56}$Fe} and other lines near 1.24, 1.81 and 2.1 MeV. Capture line near 7.6 MeV also exist. These photons will be subject to Compton (Incoherent) scattering and pair production, except for the low energy photons and photons slowed down from Compton scattering that will undergo photoelectric effect. The energy-dependent sensitivity profile of the photon flux to {$^{56}$Fe} neutron cross-section is presented in \Cref{fig:pflux_sens_ndat} where the inelastic and {$(n,2n)$} reactions dominate the sensitivities. The {$(n,2n)$} reaction threshold is at 11.2 MeV but the outgoing neutrons will be of few MeV on arriving at the center of the assembly where their photon production is low. Similarly, the inelastic reactions will produce neutrons at different energies much lower than the reaction threshold. The outgoing neutrons have low photon production capacity. All the sensitivities are concentrated around 14 MeV where the D-T neutron source peak because the source neutrons have mostly not yet experienced any collision. The small peak in inelastic sensitivity below 1 MeV correspond to the first level {$^{56}$Fe}{$(n,n1)$} reaction threshold at 846.8 keV. This level emits the 847 keV photon which gives a positive photon production term. The small dip in elastic sensitivity opposite the inelastic peak are due to neutrons already deep in the iron where more elastic scattering decreases the neutron energy below photon production threshold. The gamma heating sensitivity to neutron cross-section (not shown) have profiles similar to those of the photon flux. The photon flux sensitivity to {$^{56}$Fe} photon cross-sections is shown in \Cref{fig:pflux_sens_pdat}, as can be seen this is dominated by Compton (Incoherent) scattering with distinct peaks at 511 keV and 847 keV, with the peak at 511 keV corresponding to annihilation photons. Sensitivity to the pair production cross-section seems to grow slightly around 5 - 10 MeV where capture (7.6 MeV) and inelastic photons are produced and where pair production becomes comparable to Compton scattering. Photoelectric cross-section shows sensitivity at low energy (as expected) with a dip around 100 - 300 keV, due to absorption of scattered photons. The photon flux is scored at collisions and all the photons that have been scattered into low energies have contributions.

\subsubsection{Sensitivity of Photon Flux to Photon Cross-section in Fixed-Source Photon Transport}
For photon transport starting with an external and fixed photon source, Eq.~\eqref{eq:rel_sens2} gives the sensitivity of a photon response to photo atomic data as:

\begin{equation}\label{eq:rel_sens_sppd}
S_R,_\alpha = \frac{\langle f_p,_\alpha, \phi \rangle+\langle \phi^\dagger, q_\alpha \rangle-\langle \phi^\dagger, h_\alpha \phi \rangle}{R}. 
\end{equation}

All the terms in Eq.~\eqref{eq:rel_sens_sppd} are already defined in Eq.~\eqref{eq:rel_sens2}. The fixed photon source transport case was tested using the same iron cylinder in \Cref{fig:fnsfe}. For this test, the starting fixed source is an 8 MeV isotropic point photon source placed at the same location of the neutron source incident on the iron. This is not a coupled run. The sensitivity of the photon flux at the center of the cylinder to the {$^{56}$Fe} share of iron photon cross-sections are shown in \Cref{tab:fe_psens}. Direct perturbation reference created with a $\pm1\%$ perturbation of {$^{56}$Fe} density is included in the table for comparison and validation purposes. The sensitivity to the photon total cross-section is also calculated and this gives the statistical error reported. The sum of the sensitivities to the four partial interaction channels match the sensitivity to the total cross-section. The photon flux (\num{3.9443 e-4}\#-cm) is much lower (one order of magnitude less) in this test because the source photon has to travel across the iron before reaching the center of the cylinder, whereas in the coupled problem of the iron cylinder many photons are born close to the center. This is also the same reason for the large sensitivity (\num{-6.3490}), the photons cross several mean free paths of iron. The sensitivities are dominated by Compton scattering and pair production. At 8 MeV in iron, pair production is significant and Compton scattering dominates, compared to photoelectric effect which dominates at low energy due to high energy photons slowing down through Compton scattering. The good agreement observed between the OpenMC and direct perturbation sensitivities at 1\% and within one standard deviation validates the fixed photon source transport sensitivity coefficient.

\begin{table}[!ht]
    \centering
    \caption{Energy-integrated sensitivity in [\%/\%] of photon flux to {$^{56}$Fe} share of iron photon cross-sections. Percent relative statistical errors at 1$\sigma$ are given in parentheses, not shown for the Coherent/Rayleigh sensitivity as the statistical error is more than 10\%.}
    \begin{tabular}{lc}
        \toprule
         \text{Reaction/Isotope} & \text{$^{56}$Fe} \\ \midrule
         \text{Coherent/Rayleigh}          & \num{0.0014}  \\ 
         \text{Incoherent/Compton}     & \num{-4.0266} (1.45)  \\ 
         \text{Photoelectric}     & \num{-0.1793} (1.87)\\ 
         \text{Pair production}         & \num{-2.1444} (1.54)  \\ 
         \midrule
         \text{Total}            & \num{-6.3490} (1.41)  \\ 
         \text{direct perturbation} & \num{-6.4067} (3.12)   \\
         \bottomrule
    \end{tabular}
    \label{tab:fe_psens}
\end{table}

\subsection{FNG Dose Rate Benchmark}
\label{sec:test_problem_2}

The FNG dose rate benchmark is based on an experiment that was developed at ENEA (Italian National Agency for New Technologies, Energy and Sustainable Economic Development) in 2000. The experiment serves as a mock-up to match the irradiation of the ITER vacuum vessel to a point of significant activation. The experiment involved two different irradiation campaigns and the shutdown dose rate (SDR) at different cooling times and other nuclear responses were measured. 14 MeV neutrons from a D-T reaction are used to perform pulse irradiation of the experimental assembly. The assembly is made of block of stainless steel and water equivalent material (perspex). The SDR was measured in a central cavity within the assembly after several days of irradiation. More details on the dimensions of the assembly, the irradiation history of the experimental campaign, and other benchmark information can be found in the benchmark documentation~\cite{kodeli2021sinbad}. The benchmark has been used extensively to verify codes and methods used in SDR calculations~\cite{batistoni2002benchmark,seidel2002measurement,eade2022new,davis2010benchmarking,sauvan2020d1suned,peneliau2025generic}.

This problem was chosen to verify the sensitivity of the SDR in the direct one-step (D1S) method using the coupled transport sensitivity analysis developed and implemented in this work. In the D1S method ~\cite{valenza2001proposal}, a single coupled neutron-photon transport calculation is performed and the prompt photon production is replaced with decay photons produced from radionuclides that would have been produced from material activation in the rigorous two-step (R2S) method~\cite{chen2002rigorous}. The R2S is the reference approach involving a neutron transport, neutron activation and photon transport. Time correction factors are applied to the D1S results to obtain properly scaled results at different cooling times. 

The D1S method outputs the radionuclides contributing to the dose which is a kind of sensitivity analysis on its own. However, this doesn't inform about the sensitivity to the different nuclear reactions associated with the radionuclides which can be obtained from an adjoint/GPT sensitivity analysis. The FNG dose rate benchmark has been previously analyzed to verify and validate OpenMC's D1S and R2S SDR capabilities ~\cite{peterson2024development, romano2026implementation}. Thus the analysis in this paper will be focused on the sensitivity of the SDR (computed with OpenMC for the benchmark) to the neutron and photon cross-sections employed during the coupled transport simulation. The SDR considered is at zero cooling time and the contributions from the different radionuclides have been combined into one SDR value. Other cooling times will require the application of the time correction factors to the SDR sensitivities due to the contributing radionuclides. ENDF/B-VIII.0 data is used for this benchmark problem. The track length estimator is employed in the sensitivity tally for this problem because the detector cell under consideration representing the central cavity for the SDR measurement (Cell 651) contains air where the collision estimator will be challenged in getting a detector score due to rare photon collisions in air. The default OpenMC tally for this problem also employs the same estimator for the very same reason.

The density of the most abundant nuclide in the problem ({$^{56}$Fe}) is subject to a $\pm5\%$ perturbation to calculate the direct perturbation coefficient of the SDR sensitivity to the neutron and photon total cross-sections. The OpenMC sensitivities to the total cross-section data are compared to the density perturbation reference in \Cref{tab:fng_sdr_sens_npdat}. The agreement is good (within 10\%) and it is within three standard deviations. Most of the difference is due to discrepancy between the sensitivity to photon data as the neutron data sensitivity agree to about 3.3\%. The neutron and photon data correspond to the sum of all the {$^{56}$Fe} partial neutron reaction and photon interaction channel sensitivities. On the direct perturbation column in \Cref{tab:fng_sdr_sens_npdat}, the total of the neutron and photon data sensitivity compared to the density perturbation should match as we had that consistency in the iron cylinder problem to within 1.3$\sigma$ (see \Cref{tab:sens_coeff_cell_17_dens}). It is not the case in the FNG problem for reasons that are hard to pin point at the moment, even though the difference in the FNG case is within 5.4\% at 1.1$\sigma$. The sensitivities are negative as in the iron cylinder problem because the neutrons and photons are attenuated by {$^{56}$Fe} in steel. Thus increased {$^{56}$Fe} density means less particle flux will reach the central cavity. However, the sensitivity to photon data dominates the sensitivities since the decay photons born everywhere in the steel have to travel more distance to reach the central cavity compared to the neutron source which is closer to the central cavity.

\begin{table}[!ht]
    \centering
    \caption{Energy-integrated sensitivity in [\%/\%] of SDR to {$^{56}$Fe} neutron and photon total cross-section. Percent relative statistical errors at 1$\sigma$ are given in parentheses.}
    \begin{tabular}{lcc}
        \toprule
         \text{Perturbed parameter} & \text{Direct perturbation} & \text{OpenMC} \\ \midrule
         \text{Neutron data}          & \num{-0.2337} (6.93)\ & \num{-0.2414} (5.43)  \\ 
         \text{Photon data}     & \num{-0.6236} (4.12)\ & \num{-0.7493} (1.09) \\ 
         \text{Total}     & \num{-0.8573} (3.57)\ & \num{-0.9907} (1.88) \\ 
         \text{Density}     & \num{-0.9046} (3.16)\ & \num{-0.9907} (1.88) \\ 
         \bottomrule
    \end{tabular}
    \label{tab:fng_sdr_sens_npdat}
\end{table}

\begin{figure}[!ht]
    \centering
    \includegraphics[scale=0.9]{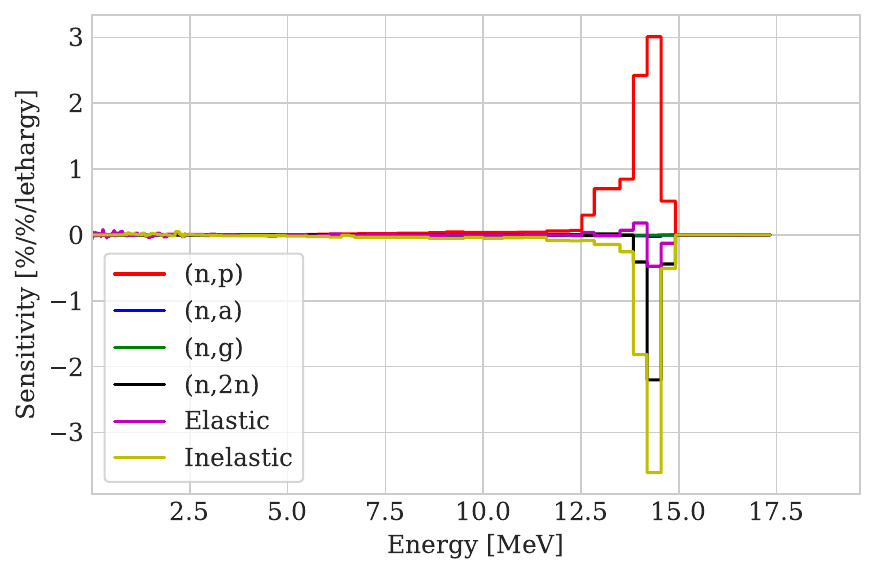}
    \caption{Sensitivity of SDR in the central cavity of the FNG dose rate benchmark to {$^{56}$Fe} neutron cross-sections.}
    \label{fig:sdr_sens_ndat}
\end{figure}

\begin{figure}[!ht]
    \centering
    \includegraphics[scale=0.9]{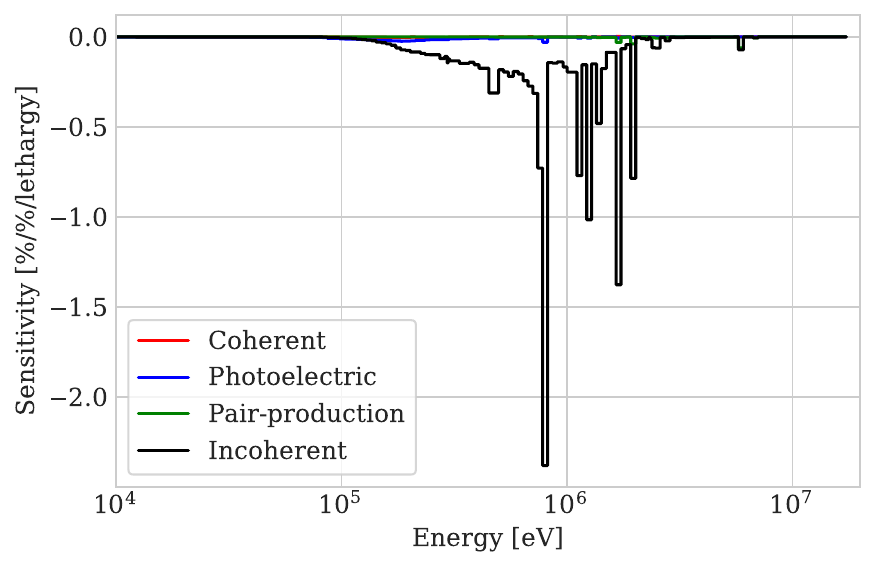}
    \caption{Sensitivity of SDR in the central cavity of the FNG dose rate benchmark to {$^{56}$Fe} share of the photon cross-sections.}
    \label{fig:sdr_sens_pdat}
\end{figure}

The sensitivities as a function of neutron energy for the SDR in the central cavity of the FNG dose rate benchmark to {$^{56}$Fe} neutron cross-sections is shown in \Cref{fig:sdr_sens_ndat}. The \text{$(n,p)$} reaction peak around 14 MeV is noticeable due to the large {$^{56}$Fe}\text{$(n,p)$} cross-section at the source energy. This reaction is responsible for the radionuclide ({$^{56}$Mn}) that dominate the SDR immediately after shutdown. The SDR sensitivity to {$^{56}$Fe} share of iron photon cross-sections is also shown in \Cref{fig:sdr_sens_pdat}. This plot shows a number of notable dips on the SDR sensitivity to Incoherent cross-section around 847 keV, 1.81 MeV and 2.11 MeV. These dips corresponds to the decay photons from {$^{56}$Mn}. Dips around 1.2 - 1.3 MeV are likely due to {$^{60}$Co}. The incoherent scattering has negative sensitivity because it removes the photon out of energies and directions required to reach the detector. Compton scattered photons have lower energies, lower flux-to-dose conversion coefficients, and higher probability of photoelectric absorption in steel. In other words, it makes the photon less important even if it's not absorbed. Pair production and photoelectric effect show insignificant sensitivities to the SDR. Photoelectric effect in iron is only important below about 100 - 150 keV. The decay photons responsible for the SDR are at 0.3 - 2 MeV where Incoherent scattering is dominant. In this problem, the SDR is the decay photon flux weighted by flux-to-dose conversion coefficients which increase with energy. The photons have to stream into the central cavity containing air, thus the low energy photons have low probabilities of making contributions because of absorption in steel before they reach the cavity.

\section{Conclusion}
\label{sec:conclusion}

This work implemented fixed-source adjoint sensitivity and CLUTCH/GPT capabilities in the Monte Carlo code OpenMC for coupled radiation transport simulation problems. The coupled sensitivity analysis was tested on the FNS Clean Benchmark Experiment on iron and the FNG dose rate benchmark. The comparison of OpenMC results to direct perturbation estimates was used to verify the accuracy of the calculated sensitivity coefficients. The OpenMC and direct perturbation sensitivities are in good agreement and generally within one or two standard deviations. Only in few cases the agreement is within three standard deviations. 

The methodology presented is able to resolve distinct prompt and decay photon spectra, with each feature traceable to a specific line or interaction. It shows the lines and reactions driving the response of interest. The tests performed show that both in the prompt and decay photon problems, the {$(n,2n)$} and inelastic reactions drive most of the negative sensitivities of coupled responses as these reactions remove high energy neutrons from the systems and produce low energy neutrons with low probabilities of producing important photons. In addition, the decay photon problem exhibit positive sensitivity to the {$(n,p)$} reaction because this reaction produces the radionuclide that emit a significant amount of important photons. Moreover, since the perturbation in a nuclide density changes the nuclide macroscopic cross-sections, the method also provides sensitivity to nuclide density from the sum of the neutron and photon total cross-section sensitivities, which agreed well with the direct density perturbations for the responses considered.

The sensitivity analysis will enable the propagation of nuclear data uncertainty through fusion energy system simulation. One of the many extensions of this work is to propagate photo atomic cross-section uncertainties when their covariance data become available, in addition to propagate neutron cross-section uncertainties with currently available covariances. Nuclide sensitivities can also be employed to analyze uncertainties due to density manufacturing tolerances and impurity compositions. These uncertainty analyses are important to fusion reactor design safety, economics, and licensing with the regulator. With FNS and FNG based measurements (gamma heating, SDR), future work can apply the sensitivities in nuclear data adjustment from integral measurements, to improve cross-sections, reduce cross-sections covariances, and inform how representative a benchmark is of a design (ITER, DEMO). The coupled neutron-photon sensitivities extend this application to photon responses which are rarely covered. The D1S method already provides us with the means to identify the radionuclides that drive the SDR. However, the sensitivity based identification of the reactions that drive the SDR will guide which cross-sections will need new measurements or evaluations to reduce the dose uncertainty. This nuclear data prioritization approach will be useful when design target accuracy requirements (TARs) are developed for the SDR of fusion reactor designs.

\pagebreak
\section*{Acknowledgments}

This work was supported by Commonwealth Fusion Systems under RPP036: Nuclear Modeling. 

\pagebreak
\bibliographystyle{style/ans_js}                                                                           
\bibliography{bibliography}

\end{document}